\documentclass[11pt,a4paper]{article}
\usepackage{jcappub}
\usepackage[T1]{fontenc}
\usepackage{booktabs}
\usepackage{siunitx}
\usepackage{bm}
\usepackage{subcaption}
\usepackage{bbm}
\usepackage[table]{xcolor}
\usepackage{amsmath}
\usepackage{hyperref}
\usepackage{doi}
\usepackage{mathtools}
\usepackage{rotating}

\usepackage{comment}

\newcommand{\kms}{\ensuremath{\,\mathrm{km\,s^{-1}}}}
\newcommand{\Msun}{\ensuremath{M_\odot}}

\newcommand{\vmin}{\ensuremath{v_{\rm min}}}
\newcommand{\vesc}{\ensuremath{v_{\rm esc}}}

\newcommand{\Rvir}{\ensuremath{R_{\rm vir}}}

\title{Gravitational manoeuvre of dark matter: A universal modification of the Galactic velocity distribution}

\author{Adam Cervenka,}
\author{Marek Matas}

\affiliation{Faculty of Nuclear Sciences and Physical Engineering, Czech
Technical University in Prague,\\ B\v{r}ehov\'a 7, 115 19 Prague 1,
Czech Republic}

\emailAdd{marek.matas@fjfi.cvut.cz}

\abstract{
The mechanisms proposed to populate the high-velocity tail of the Galactic dark matter distribution, such as cosmic-ray upscattering, solar reflection and blazar boosting, all require a non-gravitational interaction, and their amplitude is therefore controlled by an unknown cross section, mediator, and mass. Gravitational deflection by stars and black holes acts on every direct detection dark matter candidate with the same strength. We quantify the cumulative effect of stellar slingshots in the Milky Way over the course of its history and find it to be negligible for both direct detection and halo structure. Applied to the standard halo model, stellar slingshots change the inverse mean speed $\eta(\vmin)$ by only $\mathcal{O}(10^{-9})$ across the range relevant to direct-detection experiments. Over the history of the Galaxy, they redistribute approximately $2\times10^{5}\,\Msun$ of dark matter, several orders of magnitude less than required to transform a cuspy halo into a cored one. We release the Galactic transition matrix, a tabulated operator that maps any input velocity distribution onto its slingshot-corrected form. We also release modular code in which the halo model, stellar distribution and population history can be replaced to describe other galaxies or astrophysical systems. 
}

\begin{document}
\makeatletter
\gdef\@fpheader{}
\makeatother

\maketitle

% =====================================================================
\section{Introduction}
% =====================================================================

The velocity distribution of dark matter (DM) in the solar neighbourhood enters the rate of every terrestrial direct-detection experiment. The high-velocity tail is particularly important, as faster particles carry more kinetic energy and can produce larger energy deposits. For sufficiently light DM, only particles in this tail may carry enough energy to exceed the experimental detection threshold~\cite{Kuhlen2010,Mao2013,EvansOHareMcCabe2019}.

A number of mechanisms that populate this tail have been studied.
Galactic cosmic rays upscatter halo particles to
semi-relativistic speeds \cite{BringmannPospelov2019,Ema2019,CappielloBeacom2019,Dent2020},
particles gravitationally focused into the Sun scatter off the hot solar
plasma and are reflected outwards with a boosted spectrum
\cite{An2018,Emken2022}, and relativistic blazar jets accelerate the dark matter
in the density spike around the central black hole
\cite{Wang2022,Granelli2022}. Several of these already set competitive limits.
They share a common feature: each converts a flux of energetic Standard Model
particles into a fast dark matter population using a scattering
interaction. The size of the effect is therefore proportional to a cross section and
depends on the mediator and the dark matter mass.

Gravitational interaction is an exception. It acts on every direct detection dark matter candidate independent of its mass, spin, or
mediator. Its consequences for the velocity distribution have been worked
out in several settings. Gravitational focusing of the dark matter wind by the Sun shifts the phase of the annual modulation by more than ten days for low-threshold experiments \cite{Lee2014}, while the Earth's own potential can imprint a diurnal signature \cite{KouvarisNielsen2015}. The distribution of dark matter particles gravitationally bound to the solar system has also been studied \cite{Peter2009,VanTilburg2021}.

The effect of stellar gravitational scattering on the galactic scale has not been quantified. Deflection by a moving star can change a dark matter particle's speed, as in the gravitational slingshot used in spacecraft navigation~\cite{Berg2023}. A single encounter transfers little, but the Milky Way
contains $\mathcal{O}(10^{11})$ stars~\cite{schrimpf_history_2024} and has existed for~$\sim\!13.6$~Gyr, so whether the accumulated transfer matters is a quantitative
question. Ref.~\cite{ChenSlingshot2014} proposed that repeated slingshot
encounters with massive first-generation stars heat the inner halo enough to
convert a cuspy density profile into a cored one, and thereby account for the
cusp--core discrepancy \cite{FloresPrimack1994,Moore1994,deBlok2010}.

We simulate individual encounters and combine the resulting scattering flow with the spatial distribution and population history of eleven stellar classes. The result is a linear operator, which we call the Galactic transition matrix. It separates the local two-body dynamics from the Galactic model and can be applied to any initial speed distribution without repeating the trajectory simulation~\cite{Lacroix2020,Shpigel2026,Zhang2026, EvansOHareMcCabe2019}. Stellar encounters move particles from the bulk of the distribution toward larger speeds. For the standard halo model, the relative change in the inverse mean speed is only $\mathcal{O}(10^{-9})$, far below both the statistical reach of any current or planned detector and the residual halo-modelling uncertainty~\cite{Folsom2025}. The total redistributed mass is approximately $2\times10^5 M_\odot$, four orders of magnitude below the DM mass within a representative kpc-scale core. Stellar slingshots have, therefore, a negligible effect in a Milky Way-like system both on the direct detection experiments and on the spatial distribution of DM.

We make the code publicly available, allowing for the inputs to be modified and applied to alternative dark matter velocity distributions, other galaxies, and astrophysical systems~\cite{OurZenodo}.

% =====================================================================
\section{From stellar encounters to the Galactic transition matrix}
\label{sec:method}
% =====================================================================

\subsection{Single-star velocity transfer}

We work in a cubic volume comoving with a star of mass $M_s$ and radius $R_s$. The rotation curve of the Milky Way is approximately flat over the region that dominates the overlap between stars and dark matter \cite{Eilers2019}, so we fix the stellar orbital speed at $U=200\kms$ \cite{sofue_mass_2013}. The star is treated as a homogeneous sphere, so that its potential is Keplerian outside $R_s$ and harmonic inside it. An incident DM particle with Galactic velocity $\mathbf v$ has stellar-frame velocity $\mathbf u=\mathbf v-\mathbf U$. Its trajectory is a hyperbola unless it intersects the stellar surface, in which case the exterior Kepler solution is matched to the analytic interior solution. Transforming the outgoing velocity back to the Galactic frame gives the gravity-assist energy transfer.

Particles are randomly sampled from the flux through the six faces of the volume. The simulation returns the single-star velocity-transfer coefficient $\xi_s(v_o|v_i)$. It is defined as the rate at which a star of type $s$ transfers dark matter from the velocity bin $v_i$ to the velocity bin $v_o$, per unit dark matter number density. The simulation volume has been set large enough to contain all appreciable particle scatterings, such that the gravitational acceleration outside the volume can be safely neglected. We validate an analytic geometric solver against a fourth-order symplectic Yoshida integrator \cite{Yoshida1990}. The two methods agree, and the geometric solver reduces the cost of the full calculation. We simulate $10^9$ trajectories for each combination of 27 input-velocity bins and 11 stellar classes. The bins have width $\Delta v=\SI{20}{km.s^{-1}}$ and centres $v_i=(10,30,\ldots,530)\,\si{km.s^{-1}}$. We neglect general-relativistic corrections for black holes and compact stars, since they are relevant only at radii so small that the corresponding encounters make a negligible contribution to the final dark matter velocity distribution.

\subsection{Stellar populations and dark matter distribution}

\begin{figure}[t]
  \centering
   \includegraphics[width=0.92\textwidth]{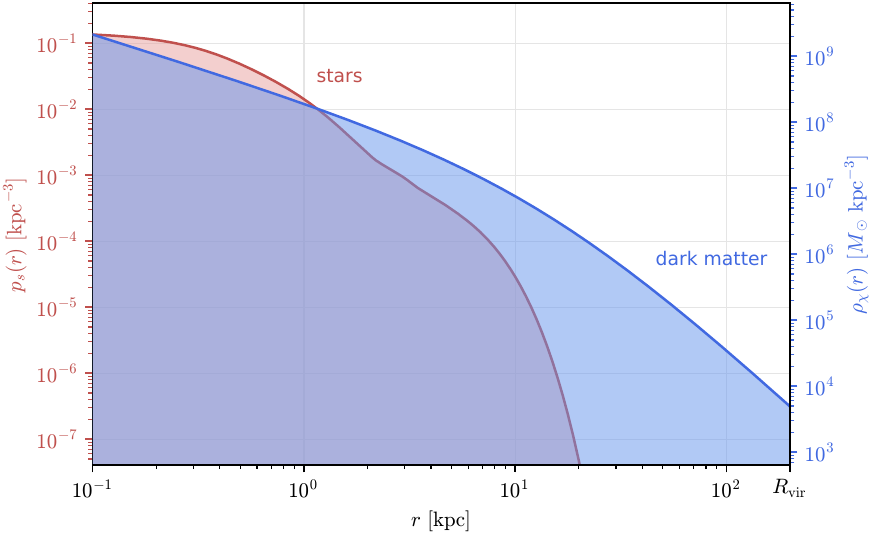}
  \caption{The stellar spatial probability density $p_s(r)$ of the analytic Milky Way model of Ref.~\cite{Sormani2022} (left axis, red curve) and the NFW
    dark matter density $\rho_{\chi}(r)$ of Eq.~\eqref{eq:nfw} (right axis,
    blue curve). The stellar component is confined within
    $\sim\!26$~kpc while the halo extends to $\Rvir=200$~kpc, so the two
    overlap over only a small fraction of the halo volume.}
  \label{fig:density}
\end{figure}

The cumulative rate depends on the overlap of the stellar and DM distributions. We adopt the NFW profile \cite{NFW1996} for the DM halo given by
\begin{equation}
  \rho_{\chi}(r) = \frac{\rho_0}{\dfrac{r}{R_\text{NFW}}\left(1+\dfrac{r}{R_\text{NFW}}\right)^{2}}\,.
  \label{eq:nfw}
\end{equation}
Here we set $R_{\rm NFW}=14.46$~kpc and
$\rho_0=0.566~\mathrm{GeV\,cm^{-3}}$~\cite{Cirelli2024}. 
We adopt a virial radius of $R_{\rm vir}=200$~kpc~\cite{Cirelli2024}, which defines the outer boundary of our integration. We assume that the spatial and temporal profiles of each stellar population of class $s$ can be factorised as
\begin{equation}
    n_s(r,t) = N_s(t)\,p_s(r).
\end{equation}
The population history $N_s(t)$ gives the total number of objects of class
$s$ present at Galactic time $t$, where $t=0$ denotes the formation of the
Milky Way and $T_{\rm MW}=13.808~{\rm Gyr}$ its present age, which we approximate by the age of the Universe~\cite{hergt_times_2024}. The spatial probability density $p_s(r)$ is normalised as
\begin{equation}
    \int \mathrm{d}^3r\,p_s(r) = 1
\end{equation}
and is set to be proportional to the analytic fits of the stellar mass distribution done by Sormani et al.~\cite{Sormani2022}. We show the stellar and NFW distributions together in Fig.~\ref{fig:density}.

To determine the population histories $N_s(t)$, we consider 11 classes of stellar objects,
\begin{equation}
    \mathcal S
    =
    \{
    \underbracket{\mathrm{O,B,A,F,G,K,M}}_{\text{\scriptsize main-sequence stars}},
    \mathrm{BD},
    \underbracket{\mathrm{WD,NS,BH}}_{\text{\scriptsize stellar remnants}}
    \}\,.
\end{equation}

\begin{table}[t]
 \centering
 \caption{Stellar populations and representative parameters used in the
 simulations. The intervals $[m_s^-,m_s^+]$ define the adopted initial-mass
 ranges of the main-sequence classes and brown dwarfs, and the ranges of
 progenitor masses for the stellar remnants. The main-sequence mass intervals
 follow the empirical mass--spectral-type calibration of
 Ref.~\cite{HabetsHeintze1981}, bounded from above by the largest stellar
 masses~\cite{Massey2001EAA} and from below by the hydrogen-burning
 limit~\cite{EAA2001BD}. Every star below $\sim\!8\,M_\odot$
 eventually ends as a white dwarf~\cite{laughlin_end_1997,Heger2003}, although
 within $T_{\rm MW}$ only stars above the turn-off mass have done so. The
 representative masses $M_s$ and radii $R_s$ are benchmark values used in
 the single-object scattering simulations. For O--M stars, the present-day
 populations $N_s^{\rm today}$ are estimates obtained from the local
 spectral-type fractions of Ref.~\cite{Mamajek}.}
 \label{tab:stellar_master}

 \small
 \setlength{\tabcolsep}{4pt}

 \begin{tabular}{lccccccc}
 \toprule
 Type
 & $[m_s^-,m_s^+]~[M_\odot]$ & Ref.
 & $M_s~[M_\odot]$ & $R_s$ & Ref.
 & $N_s^{\rm today}$ & Ref. \\
 \midrule
 O  & $16$--$150$     & \cite{HabetsHeintze1981,Massey2001EAA}
    & $60$    & $10\,R_\odot$       & \cite{Massey2001EAA}
    & $1.51\times10^{5}$  & \cite{Mamajek} \\
 B  & $2.1$--$16$     & \cite{HabetsHeintze1981}
    & $5$     & $2.7\,R_\odot$      & \cite{Massey2001EAA}
    & $1.18\times10^{8}$  & \cite{Mamajek} \\
 A  & $1.4$--$2.1$    & \cite{HabetsHeintze1981}
    & $2.15$  & $2.418\,R_\odot$    & \cite{Monnier2012}
    & $1.81\times10^{9}$  & \cite{Mamajek} \\
 F  & $1.04$--$1.4$   & \cite{HabetsHeintze1981}
    & $1.25$  & $1.2\,R_\odot$      & \cite{Massey2001EAA}
    & $9.37\times10^{9}$  & \cite{Mamajek} \\
 G  & $0.8$--$1.04$   & \cite{HabetsHeintze1981}
    & $1$     & $1\,R_\odot$        & [-]
    & $1.78\times10^{10}$ & \cite{Mamajek} \\
 K  & $0.45$--$0.8$   & \cite{HabetsHeintze1981}
    & $0.8$   & $0.7\,R_\odot$      & \cite{Massey2001EAA}
    & $3.90\times10^{10}$ & \cite{Mamajek} \\
 M  & $0.075$--$0.45$ & \cite{EAA2001BD,HabetsHeintze1981}
    & $0.2$   & $0.2\,R_\odot$      & \cite{Massey2001EAA}
    & $2.19\times10^{11}$ & \cite{Mamajek} \\
 BD & $0.01$--$0.075$ & \cite{EAA2001BD}
    & $0.04$  & $0.1\,R_\odot$      & \cite{Oppenheimer1998}
    & $1.0\times10^{11}$  & \cite{Muzic2017} \\
 \midrule
 WD & $0.075$--$8$    & \cite{laughlin_end_1997,Heger2003}
    & $1.018$ & $0.008098\,R_\odot$ & \cite{Bond2017}
    & $1.15\times10^{10}$ & \cite{Napiwotzki2009} \\
 NS & $8$--$20$       & \cite{Heger2003}
    & $1.4$   & $12\,{\rm km}$      & \cite{Heiselberg2001EAA}
    & $1.0\times10^{9}$   & \cite{Sartore2010} \\
 BH & $20$--$150$     & \cite{Heger2003,Massey2001EAA}
    & $13.8$  & $45\,\mathrm{km}$   & \cite{Ramachandran2025}
    & $1.2\times10^{8}$   & \cite{Olejak2020} \\
 \bottomrule
 \end{tabular}
\end{table}

\noindent
Here BD, WD, NS, and BH denote brown dwarfs, white dwarfs, neutron stars,
and stellar-mass black holes, respectively. Each class is represented in the
gravitational-scattering calculation by a characteristic mass interval $[m_s^-,m_s^+]$, simulated typical mass $M_s$, and radius
$R_s$, listed in \autoref{tab:stellar_master}.

\begin{figure}[t]
  \centering
  \includegraphics[width=0.99\textwidth]{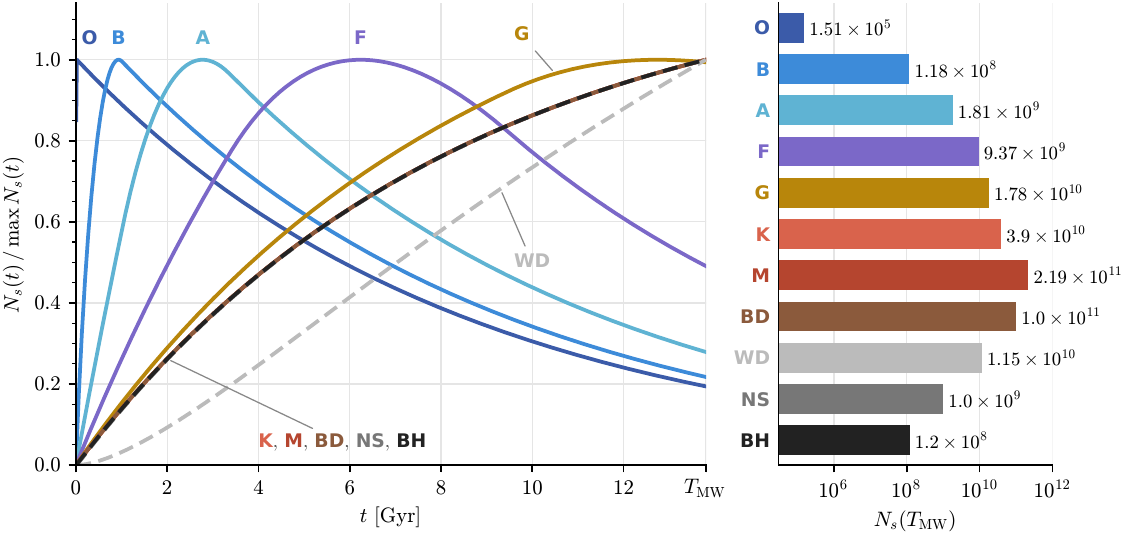}
  \caption{Normalised number of stars $N_s(t)$ of each type over the history of the Milky
    Way, from the solution of Eq.~\eqref{eq:numberofstars} with a Chabrier IMF
    \cite{chabrier_initial_2005} and an exponentially declining star-formation rate
    with $\gamma=0.119$~Gyr$^{-1}$ \cite{AumerBinney2009}.
    $T_{\text{MW}}$ marks the present. Long-lived types accumulate monotonically; the
    O and B populations saturate within $\sim\!1$~Gyr and then decline as star
    formation fades.}
  \label{fig:stellar-history}
\end{figure}

Population histories are constructed from a
Chabrier initial mass function $\phi(m)$~\cite{chabrier_initial_2005}, which specifies the relative number of newly formed objects as a function of their mass $m$. The time
dependence of their formation is described by an exponentially declining
star-formation rate~\cite{AumerBinney2009},
\begin{equation}
    \psi(t) \propto
    \exp\left(-\gamma t\right),
    \qquad
    \gamma=0.119~{\rm Gyr}^{-1},
\end{equation}
and a mass-dependent main-sequence lifetime $\tau_\star(m)$, for which we adopt
the analytic fit of Hurley, Pols \& Tout~\cite{hurley_comprehensive_2000} at solar metallicity ($Z=0.02$).
With $M \equiv m/M_\odot$,
\begin{align}
  \tau_\star(m) &= \max(\mu, x)\,\tau_{\mathrm{BGB}}(M),
  \quad
  \tau_{\mathrm{BGB}}(M) = \frac{a_1 + a_2 M^{4} + a_3 M^{5.5} + M^{7}}
                                {a_4 M^{2} + a_5 M^{7}}\times 10^{-3}\ \mathrm{Gyr},
  \label{eq:lifetime}\\[4pt]
  \mu &= \max\!\Big[\,0.5,\; 1 - 0.01\max\!\big(a_6 M^{-a_7},\; a_8 + a_9 M^{-a_{10}}\big)\Big],
  \qquad x = 0.95.
  \label{eq:lifetime_mu}
\end{align}
The coefficients $a_1$--$a_{10}$ are evaluated at solar metallicity and tabulated in
Ref.~\cite{hurley_comprehensive_2000}, Appendix A. Their fit reproduces stellar models to within
5 per cent over the mass range considered here. For main-sequence stellar classes and brown dwarfs, the number of stars present at
Galactic time $t$, up to an overall normalisation, is
\begin{equation}\label{eq:numberofstars}
    \widetilde N_s(t)
    =
    \int_{m_s^-}^{m_s^+} \,\mathrm{d}m\,\phi(m)
    \int_{\max[0,t-\tau_\star(m)]}^{t}
    \,\mathrm{d}t'\,\psi(t') .
\end{equation}
Each population history is normalised to the observed present-day population (listed in Tab.~\ref{tab:stellar_master}) as
\begin{equation}
    N_s(t)
    =
    N_s^{\rm today}
    \frac{\widetilde N_s(t)}
         {\widetilde N_s(T_{\rm MW})},
\end{equation}
such that $N_s(T_{\rm MW})=N_s^{\rm today}$. For white dwarfs, neutron stars, and black holes, we instead integrate the
death rate of their progenitor populations and assume that the resulting
remnants persist. The calculated stellar histories are shown in
Fig.~\ref{fig:stellar-history}. Massive main-sequence populations closely
track the declining star-formation rate because of their short lifetimes,
whereas long-lived low-mass stars and compact remnants accumulate over
Galactic history.

\subsection{Construction of the Galactic transition matrix}

The off-diagonal Galactic transition probability is obtained by integrating
the single-star transfer over the spatial and temporal stellar populations as
\begin{equation}
    \widetilde P(v_o|v_i)
    =
    \frac{1}{M_{\rm halo}}
    \sum_{s\in\mathcal S}
    \int_0^{R_{\rm vir}} \mathrm{d}^3r
    \int_0^{T_{\rm MW}} \mathrm{d}t\,
    \xi_s(v_o|v_i)\,
    \rho_\chi(r)\,
    p_s(r)\,
    N_s(t),
    \qquad v_o\neq v_i ,
\end{equation}
where 
\begin{equation}
    M_{\rm halo}
    =
    \int_{0}^{R_{\rm vir}} \mathrm{d}^3 r\, \rho_\chi(r) = 1.00\times10^{12}\,\Msun\,.
\end{equation}
The result is the fraction of the Galactic dark-matter population transferred
from the input velocity bin $v_i$ to the output bin $v_o$ over
the history of the Galaxy. We complete this into a conditional transition probability by assigning
the remaining probability to the diagonal,
\begin{equation}
P^{\rm full}(v_o|v_i)=
\begin{cases}
    \widetilde P(v_o|v_i),
    & v_o\neq v_i, \\[1ex]
    1-\displaystyle\sum_{v_k\neq v_i}
    \widetilde P(v_k|v_i),
    & v_o=v_i .
\end{cases}
\label{eq:Pfull}
\end{equation}
Consequently,
\begin{equation}
    \sum_o P^{\rm full}(v_o|v_i)=1
\label{eq:Pfull_norm}
\end{equation}
for every input bin $v_i$.

The incoming dark matter distribution contains only particles gravitationally
bound to the Milky Way, $v_i<v_{\rm esc}$, and is discretised into 27 velocity
bins of width $\Delta v=20~\mathrm{km\,s^{-1}}$. Gravitational encounters can,
however, accelerate particles beyond the Galactic escape velocity, so the
simulation contains additional outgoing bins with $v_o\geq v_{\rm esc}$.
The full transition matrix is therefore rectangular, with 27 incoming and
47 outgoing velocity bins.

For applications to the bound Galactic dark matter distribution, we remove
the rows corresponding to $v_o\geq v_{\rm esc}$ after the full transition
probability has been normalised. This defines the square $27\times27$
Galactic transition matrix $\mathbf P$ with elements
\begin{equation}
    P_{oi}\equiv P^{\rm full}(v_o|v_i),
    \qquad
    v_o<v_{\rm esc}.
\label{eq:Pbound}
\end{equation}
The truncated matrix is not renormalised, since the removed probability
corresponds to particles that have escaped the Galactic halo.  

The matrix can be applied directly to an arbitrary Galactic dark matter
speed distribution without repeating the gravitational-scattering
calculation. We discretise the input speed distribution using the same
velocity binning and represent it by the vector $\mathbf f_\chi$.
The manoeuvre-modified distribution is then obtained by the matrix
multiplication
\begin{equation}
    \mathbf f'_\chi=\mathbf P\,\mathbf f_\chi,
\label{eq:operator}
\end{equation}
or, equivalently, component by component,
\begin{equation}
    f'_o=\sum_i P_{oi}f_i.
\end{equation}

\begin{figure}[t]
  \centering
  \includegraphics[width=0.950\textwidth]{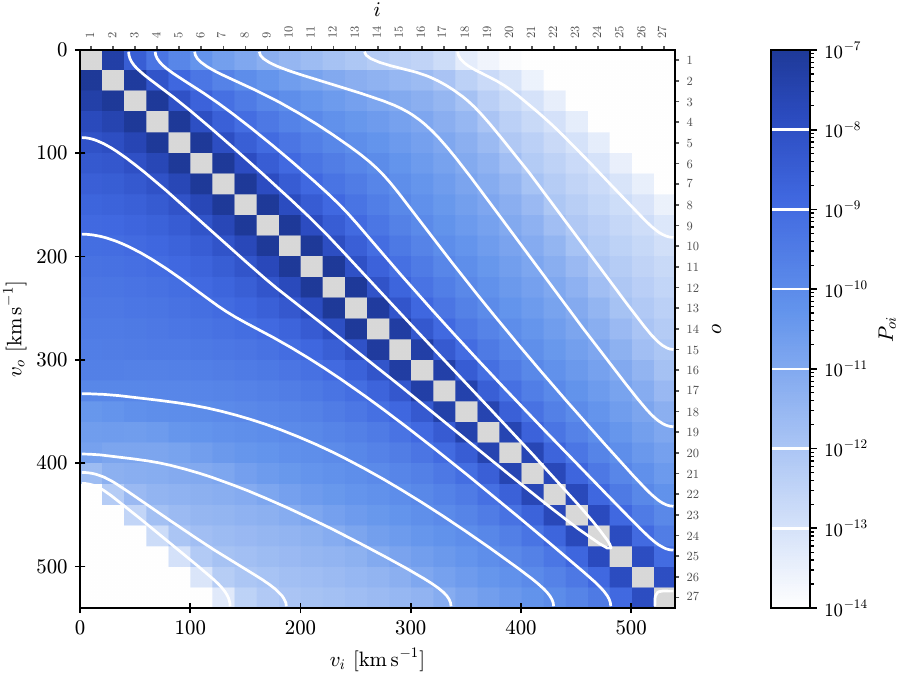}
  \caption{The Galactic transition matrix over the bound output range, that is the first
    $27$ output bins. Colour gives the magnitude of the transfer
    from input speed $v_i$ to output speed $v_o$, white contours are decadic logarithms of the same quantity, and white
    squares trace the ridge.
    Bins are $\Delta v=20\kms$ wide. The weight lies in a narrow band beside the
    diagonal and falls steeply away from it, so the manoeuvre acts as a
    short-range diffusion in speed. The empty corners are the region
    $|v_o-v_i| > 2U$, which is inaccessible in a single
    encounter.}
  \label{fig:matrix}
\end{figure}

The full $27\times27$ bound transition matrix used in our calculations is shown in Fig.~\ref{fig:matrix} (and made publicly available in a linked Zenodo repository~\cite{OurZenodo}). It provides an interaction model-independent mapping from any chosen Galactic speed distribution to its gravitational-manoeuvre-modified form, without requiring a new simulation of the stellar encounters.

% =====================================================================
\section{Impact on direct-detection observables}
\label{sec:dd}
% =====================================================================

We now apply the matrix to the standard halo model, a Maxwell--Boltzmann
distribution truncated at the escape speed,
\begin{equation}
  f_{\rm SHM}(v) = \mathcal{N}^{-1} v^{2}
    \exp\!\left(-\frac{v^{2}}{v_0^{2}}\right)\Theta(\vesc - v)\,,
  \label{eq:shm}
\end{equation}
with $v_0=220\kms$, $\vesc=540\kms$ \cite{10.1111/j.1365-2966.2007.11964.x}, and $\mathcal{N}$ set to unit-normalise the distribution.

\begin{figure}[t]
  \centering
  \includegraphics[width=0.950\textwidth]{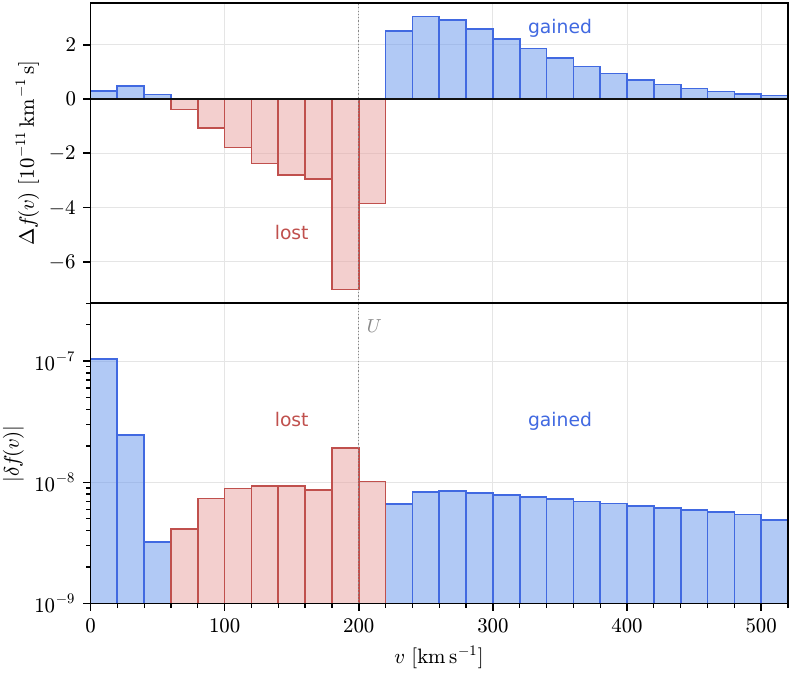}
  \caption{Effect of gravitational manoeuvre on the standard halo model.
    \textbf{Upper panel}: the absolute change $\Delta f(v)$. \textbf{Lower panel}: the relative change
    $|\delta f| = |\Delta f/f|$. Bins below the stellar orbital speed
    $U=200\kms$ lose particles to bins above it.}
  \label{fig:distribution}
\end{figure}

Figure~\ref{fig:distribution} shows the result. The absolute change
$\Delta f(v)$ peaks at $ \sim 7\times10^{-11}\
\mathrm{km^{-1}\,s}$, and the relative change
$\delta f = \Delta f / f$ stays within the order of $10^{-8}$ over the bulk of the
distribution, rising to $\sim\!10^{-7}$ only in the lowest bins where $f$
itself is small. The motion of the star transfers energy to the dark matter particles, accelerating them from lower to higher velocities. This appears as a depletion of the low-velocity bins and an enhancement of the high-velocity tail.

The observable of interest to many direct detection experiments is the inverse mean speed $\eta$ defined as
\begin{equation}
  \eta(\vmin) = \int_{\vmin}^{\infty}\mathrm{d}u\,\frac{f(u)}{u}\,,
\end{equation}
where $v_\text{min}$ is the minimal velocity a DM particle must have to deposit a set combination of energy and momentum onto the target. We estimate the relative change of $\delta \eta$ in the galactic frame induced by gravitational slingshot at $\mathcal{O}(10^{-9})$. For context, the corresponding uncertainty from the astrophysics is of order
unity. The spread in cross-section limits across nearly $100$ Milky Way
analogues drawn from TNG50 has recently been quantified at roughly $60\%$ about
the median \cite{Folsom2025}, and empirical reconstructions of the local speed
distribution find the tail suppressed relative to the standard halo model, by
about $20\%$ in Ref.~\cite{Shpigel2026} and by an amount set by a
generalised-Gaussian shape parameter greater than two in Ref.~\cite{Zhang2026}.
The gravitational
manoeuvre correction is smaller than these by orders of magnitude, and
well below the statistical reach of any detector. Direct-detection analyses
therefore do not need to take it into account.

% =====================================================================
\section{Impact on halo structure}
\label{sec:cuspcore}
% =====================================================================

The transition matrix can also be used to estimate the total amount of dark
matter redistributed by gravitational encounters with stars. Summing over all
transitions that change the speed bin, we find
\begin{equation}
    \mathcal{F}
    =
    \sum_i f(v_i)\,\Delta v
    \sum_{o\neq i}
    P^{\rm full}(v_o|v_i)= 2.1\times10^{-7}\,,
    \label{eq:total}
\end{equation}
corresponding to approximately $2\times10^{5}\,\Msun$ for a Galactic dark
matter mass of \linebreak${M_{\rm halo}=1.00\times10^{12}\,\Msun}$~\cite{Cirelli2024}.

This is far too small to appreciably modify the Galactic dark matter profile.
Mechanisms capable of transforming a central cusp into a core typically
redistribute $\sim10^{9}$--$10^{10}\,\Msun$ of dark matter through repeated
baryonic outflows or the dynamical friction of massive baryonic structures
\cite{PontzenGovernato2012,Governato2010,ElZant2001,Cole2011}.
Our estimate is therefore orders of magnitude smaller. Moreover,
Eq.~\eqref{eq:total} counts dark matter redistributed anywhere in velocity
space and is consequently an upper bound on the amount that could be removed
from the central halo.

The smallness of the effect follows from two-body gravitational
scattering. At fixed total mass in perturbers, the energy-transfer rate scales
with the mass of an individual one. Dividing a perturber of mass $Nm$
into $N$ objects of mass $m$ therefore suppresses the heating by a factor
$N$. Efficient gravitational heating consequently requires massive
structures such as molecular clouds, star clusters, or subhaloes rather than
individual stars. The same scaling underlies the artificial two-body heating
encountered in cosmological simulations, where individual numerical star
particles represent many real stars \cite{Ludlow2019,Ludlow2021,Ludlow2023}.

Our calculation therefore does not support the suggestion that gravitational slingshots from individual stars can resolve the cusp--core problem in the Milky Way~\cite{ChenSlingshot2014}. Our model describes
the observed stellar history of the Galaxy and does not include a hypothetical
early population of very massive first-generation stars. Nevertheless, the
perturber-mass scaling makes a substantial effect from individual stars
unlikely even in this regime. Stellar gravitational manoeuvres alter the
velocity distribution, but their integrated
effect is far too small to modify the Galactic halo structure.

% =====================================================================
\section{Model assumptions and limitations}
\label{sec:limits}
% =====================================================================

Several approximations enter our Galactic modelling. Stars are assigned a
single circular speed $U=200\kms$ and their velocity dispersion is neglected.
This is representative of the Galactic disc, but less appropriate for the
bulge and halo populations or for less massive galaxies with lower characteristic circular speeds. We further describe the dark matter by a~spatially independent speed distribution $f(v)$ rather than $f(v,r)$, assume a~smooth spherical halo, and neglect substructure. The stellar spatial
distribution is kept fixed while its normalisation evolves according to the
adopted star-formation history.

At the level of individual encounters, stars are modelled as homogeneous
spheres, and multiple encounters of the same dark matter particle are
neglected. Binary systems and the central
supermassive black hole are also omitted. Given the very small transition
probabilities obtained, these corrections are not expected to change our
conclusions. Importantly, the particle-level scattering
calculation and the Galactic population model are separated, allowing any of
these assumptions to be revised without repeating the single-star
simulations.

% =====================================================================
\section{Conclusions}
\label{sec:conclusions}
% =====================================================================
We have quantified the cumulative effect of gravitational manoeuvres by stars
on the dark matter speed distribution of the Milky Way. The calculation is
separated into two stages. First, particle trajectories around individual
stars are simulated to determine the single-star velocity-transfer
coefficients $\xi_s(v_o|v_i)$ for each stellar type. These are then combined
with the Galactic stellar populations, their history and spatial overlap with
the dark matter halo to construct the transition matrix $\mathbf P$. The
matrix maps an arbitrary Galactic dark matter speed distribution onto its
manoeuvre-modified form through a single matrix multiplication. We~provide the
full matrix together with the simulation code, allowing other dark matter
distributions, stellar populations and astrophysical systems to be considered
without repeating the single-star simulations.

Gravitational manoeuvre does not depend on a non-gravitational interaction
between dark matter and ordinary matter and is therefore common to all dark
matter candidates within the regime considered here. Its cumulative effect in
the Milky Way is minimal. The resulting modification of the
inverse mean speed relevant for direct detection is of order $10^{-9}$, far below
present astrophysical uncertainties. Over the lifetime of the Galaxy, only
$\sim2\times10^{5}\,\Msun$ of dark matter is redistributed between speed
bins, at least four orders of magnitude below the mass redistribution associated
with core formation. Gravitational manoeuvres by individual stars therefore
have a negligible effect both on direct-detection predictions and on the
large-scale structure of the Galactic dark matter halo.

Consequently, gravitational scattering by individual stars need not be
included as an additional astrophysical uncertainty in direct-detection
analyses, and it cannot account for the cusp--core discrepancy in the Milky
Way. At the same time, the transition matrix allows the effect to be evaluated for alternative velocity distributions, particularly those with different high-velocity tails, where the relative impact of gravitational manoeuvres may be enhanced.

\section*{Acknowledgements}
\noindent
M.M. acknowledges support from the CTU Mobility Project MSCA-F-CZ-III
(reg. no. CZ.02.01.01/\allowbreak 00/\allowbreak 22\_010/\allowbreak 0008601).

\section*{Data availability statement}

The data and simulation code that support the findings
of this study are openly available on Zenodo~\cite{OurZenodo}.

\bibliographystyle{JHEP}
\bibliography{refs}

\end{document}